\documentclass[11pt,a4paper]{article}
\usepackage[utf8]{inputenc}
\usepackage[T1]{fontenc}
\usepackage{lmodern,microtype}
\usepackage[margin=2.5cm]{geometry}
\usepackage{booktabs,graphicx,amsmath,amssymb,array,caption,float}
\newif\ifblind
\blindfalse

\ifblind
  \usepackage[authoryear,round]{natbib}
\else
  \usepackage[numbers,sort&compress]{natbib}
\fi
\usepackage[hidelinks]{hyperref}
\title{Techniques Outlast Timelines: How Attacker Knowledge Shapes the Resilience of APT Forensic Reconstruction}
\ifblind
  \author{Anonymous Author(s)}
\else
  \author{
  Mohammad Abdul Rehman$^{1}$, Muhammad Saqib$^{2}$, Abbas Anwar$^{3}$\\
  $^{1}$[ Future DataMinds Lab, Australia]\\
  $^{2}$[ University of Technology Sydney, Australia]\\
  $^{3}$[ University of Technology Nowshera, Pakistan]\\
  \texttt{abdul.rehman@futuredataminds.com}}
\fi
\date{}

\begin{document}
\maketitle

\begin{abstract}
Investigators reconstruct advanced persistent threat (APT) intrusions from endpoint logs, but an attacker who controls a host can delete the very records that reconstruction depends on. Earlier work has examined how benign log reduction preserves evidence, how tampering can be detected, and how detectors can be evaded; it has rarely measured how much reconstruction degrades when the deleter knows which records to target. We evaluate three reconstruction methods (a rule-based correlator, a provenance-graph tracker with gap repair, and a learned per-record classifier) on 51 attack episodes from the Windows-APT 2025 dataset, under random loss and under an attacker-knowledge ladder: deleting one's own traces, deleting the most valuable traces, and method-specific white-box optimisation. In this dataset, technique and tactic coverage are far more resilient than timelines (a retention gap of 0.32 to 0.44 at 20\% loss), and the ordering of recovered events is almost never wrong, so what is lost is events and not their order. Under random loss, quality falls roughly in proportion to the evidence removed, with no collapse. Most of the damage from an informed attacker comes from knowing its own footprint; ranking traces by value adds only 3 to 4 points of area under the resilience curve. Method-specific optimisation costs the rule-based and graph methods about 15 to 19 points but has no measurable effect on the learned classifier, whose near-perfect baseline suggests that the scripted attacks are easy to separate; we do not claim that this resistance generalises. Graph gap repair costs a little precision on intact evidence but pays off beyond roughly 20\% loss, and the ordering of the methods is unchanged under alternative quality weightings. Confidence intervals resample source files to respect dependence. The results come from one scripted dataset and should be read accordingly.
\end{abstract}


\section{Introduction}\label{sec:intro}
Advanced persistent threats (APTs) are prolonged, multi-stage intrusions in which an adversary keeps a foothold on compromised systems while executing malware, maintaining persistence, harvesting credentials and moving laterally through the network. These activities leave traces across many system artefacts, so forensic investigators usually rebuild an intrusion from endpoint logs and related telemetry: which processes ran, how they were related, in what order they ran, and which attacker techniques they represent. How well that reconstruction can be done determines what an investigation can say about the scope of a breach, who was responsible, and how to remediate it.

Investigators rarely start from complete evidence. Records go missing for mundane reasons such as retention limits, misconfigured collection and failures in log shipping \citep{nist80092}, but they can also be removed on purpose. Indicator removal and log clearing are catalogued as defence-evasion techniques in the MITRE ATT\&CK knowledge base \citep{strom2018attack}, and the anti-forensics literature has long warned that evidence may be incomplete or destroyed \citep{harris2006antiforensics,conlan2016antiforensics,casey2002error}. A method that reconstructs an attack well from a complete log may therefore fail exactly when a capable attacker has chosen what to erase, and accuracy on intact data cannot answer that robustness question.

Several lines of research sit close to this question. Log-reduction work studies what survives when records are removed by design while causal dependencies are preserved \citep{lee2013loggc,xu2016fidelity,hossain2018compaction,hossain2020dependence}, and Michael et al.\ \citep{michael2020forensic} proposed forensic-validity metrics for approximated audit logs under different threat models. Tamper-evident logging aims to detect deletion rather than to measure its consequences \citep{schneier1999secure,paccagnella2020custos}. Evasion studies show that provenance-based detectors can be fooled by adding or altering events \citep{goyal2023mimicry,mukherjee2023provninja,goyal2024rcaid,mirguard2025}, and recent work has examined how investigation changes under different telemetry conditions \citep{aptinvestbench2026} and how manipulated Windows artefacts can be exposed \citep{cafe2026}. What remains unclear is how much reconstruction quality an attacker can destroy by \emph{choosing which records to delete}, how that damage depends on what the attacker knows, and which investigative conclusions survive it.

We treat reconstruction as a robustness problem. Using 51 attack episodes from the Windows-APT 2025 dataset \citep{mozaffari2026windowsapt}, we compare three reconstruction methods built on different assumptions: a rule-based correlator, a provenance-graph tracker with optional gap repair, and a learned per-record classifier. Each method is tested under random loss and under deletion strategies that become progressively better informed, from an attacker that deletes its own traces at random to one that optimises its deletions against a particular method. Budgets are expressed both as a share of all records and as a share of the attacker's own evidence, so that knowing one's own traces can be separated from knowing which traces matter. We score structural quality (recovered processes, causal links and timeline) separately from technique and tactic coverage, because different investigative questions need different amounts of evidence. In this dataset, technique-level conclusions survive loss far better than timelines, quality falls roughly in proportion to the evidence removed under random loss, and most of the damage from an informed attacker comes from knowing its own footprint. Four research questions guide the study.
\begin{itemize}
\item \textbf{RQ1.} How does reconstruction quality degrade as evidence is progressively removed?
\item \textbf{RQ2.} Do structural and technique-level conclusions degrade alike?
\item \textbf{RQ3.} How much does attacker knowledge matter beyond simply deleting one's own traces?
\item \textbf{RQ4.} Which evidence is critical, and do different methods agree?
\end{itemize}

\noindent\textbf{Contributions.}
(1) Evidence, in this dataset, that technique- and tactic-level conclusions survive evidence deletion far better than timelines, and that the loss comes from missing events and not from mis-ordering.
(2) A controlled evaluation framework, with reference baselines, that separates trace-awareness from value-awareness through an explicit attacker-knowledge ladder and two budget scales.
(3) Resilience curves and area-under-curve summaries for three reconstruction paradigms, with confidence intervals obtained by resampling source files.
(4) Evidence that most of the damage comes from the attacker knowing its own footprint, while method-specific optimisation matters only for methods whose records depend on one another.
(5) An analysis of when graph gap repair pays off, and of how the conclusions change under alternative quality weights.

\noindent\textbf{Scope and organisation.} The study uses endpoint telemetry from a single scripted dataset, and Section~\ref{sec:threats} discusses what that means for generalisation. Section~\ref{sec:related} reviews related work, Section~\ref{sec:model} sets out the threat model, Section~\ref{sec:setup} describes the dataset and experimental setup, Section~\ref{sec:results} presents the results, Section~\ref{sec:discussion} discusses their implications, and Section~\ref{sec:conclusion} concludes.

\section{Background and Related Work}\label{sec:related}
\subsection{Provenance-based investigation and attack reconstruction}
Reconstructing intrusions from system records has a long history. BackTracker \citep{king2003backtracking} traced intrusions backwards through dependency graphs, and later systems lowered the cost of causality tracking through execution partitioning and selective logging \citep{lee2013beep,ma2016protracer,ma2018kernel}, whole-system provenance capture \citep{bates2015lpm} and multi-layer log analysis; OmegaLog, for example, bridges the semantic gap between system-level and application-level logging \citep{hassan2020omegalog}. SLEUTH \citep{hossain2017sleuth} and HOLMES \citep{milajerdi2019holmes} link suspicious information flows into attack scenarios, while NoDoze \citep{hassan2019nodoze} and tactical provenance analysis \citep{hassan2020tactical} use provenance context to triage alerts. Learning-based systems detect or investigate attacks over provenance graphs: UNICORN is an anomaly-based APT detector that summarises long-running provenance with graph sketches \citep{han2020unicorn}, and ATLAS, ShadeWatcher, KAIROS and FLASH extend learning-based investigation and detection \citep{alsaheel2021atlas,zeng2022shadewatcher,cheng2024kairos,rehman2024flash}. These systems generally consume the records they are given and are evaluated on data that is complete or sampled in a benign way. We ask what happens when an adversary decides what disappears, and we compare reconstruction paradigms (rules, graph tracking, learning) instead of proposing a new one.

\subsection{Log reduction and forensic validity}
Audit logs grow quickly, so reduction techniques discard events while trying to preserve forensic value. LogGC garbage-collects audit logs \citep{lee2013loggc}, and causality-preserving reduction removes events without changing dependencies \citep{xu2016fidelity}. Dependence-preserving compaction formulates reduction as preserving reachability \citep{hossain2018compaction}, and later work tackles dependence explosion \citep{hossain2020dependence}. FAuST evaluates a set of reduction modules inside an audit daemon using DARPA data \citep{inam2022faust}. The closest study to ours is that of Michael et al.\ \citep{michael2020forensic}, who define metrics for the forensic validity of approximated audit logs under different threat models and show that some earlier approaches preserve very little of the evidence in certain attack scenarios. These studies ask what a \emph{designed, benign} reduction preserves. In our setting the deleter is adversarial and chooses records to do damage, and we measure how that damage depends on the attacker's knowledge and on the reconstruction method.

\subsection{Log integrity, tamper evidence and anti-forensics}
Secure audit logging has been studied for decades \citep{schneier1999secure}. Custos combines a tamper-evident logging layer with a decentralised auditing protocol, and its authors argue that this leaves anti-forensic attackers with a lose-lose choice between covering their tracks and being detected \citep{paccagnella2020custos}. Taxonomies and consensus papers on anti-forensics catalogue the ways attackers hide evidence \citep{harris2006antiforensics,conlan2016antiforensics}, and guidance on log management and forensic integration stresses collection and retention \citep{nist80092,nist80086}. This line of work asks how to prevent or detect loss. We take loss as given and measure how much reconstruction survives it.

\subsection{Evasion and adversarial robustness of provenance detectors}
Provenance-based detectors have been studied under attack. Mimicry attacks make malicious activity resemble benign graph structure \citep{goyal2023mimicry}, ProvNinja evades provenance-based machine-learning detectors with adversarial system actions \citep{mukherjee2023provninja}, R-CAID embeds root-cause analysis within provenance-based detection \citep{goyal2024rcaid}, and further work addresses graph manipulation attacks \citep{mirguard2025}. These attacks change what a \emph{detector} sees by adding or altering events. They do not delete evidence to degrade \emph{reconstruction}, and they evaluate detection and not the recovery of a timeline or causal structure.

\subsection{Missing evidence, uncertainty and timelines}
Casey \citep{casey2002error} argued that digital evidence is subject to error, uncertainty and loss, and Carrier and Spafford \citep{carrier2003getting} framed digital investigation as a process analogous to physical crime-scene investigation. Automated timeline reconstruction organises low-level artefacts into sequences of events \citep{hargreaves2012timeline}. In provenance systems, Improv shows that audit-derived provenance on the DARPA Transparent Computing datasets can be incomplete or erroneous, with missing edges and out-of-order events, and adds context by querying the operating system online \citep{improv2026}. A recent taxonomy of missing logs distinguishes missing relationships, entities and attributes, including removal through anti-forensic techniques \citep{sheragent2026}. In Windows forensics, CAFE links examiner-supplied claims to normalised evidence items across artefact families and reports loss of supporting evidence and degradation of artefact-family continuity as separate outcomes; in seven controlled scenarios with three repetitions per operating system, it localised all declared target surfaces in 34 of 36 manipulated runs \citep{cafe2026}. These works detect, classify or repair gaps. We quantify how much reconstruction survives them and which conclusions are most fragile.

\subsection{Telemetry robustness, sufficiency and minimum telemetry}
APTInvestBench evaluates the robustness of autonomous APT investigation across seven SOC-inspired telemetry conditions, covering eleven large language models and four agent frameworks \citep{aptinvestbench2026}. Olegård et al.\ study logging sufficiency from the standpoint of digital forensic readiness, point out that conventional logs lack causal information, and propose tamper-resistant causal logging with ``gretel numbers'' \citep{olegard2025logging}. An empirical study of observability limits examines what telemetry can and cannot reveal in software supply chain attacks \citep{observability2026}. MITRE's work on minimum telemetry looks for the smallest set of log sources and fields that still supports robust detections \citep{mitre2026ambiguous}. Metrics research argues for causality-preserving evaluation of provenance-based detection \citep{attackstructure2025}, which motivates our structural measures. From these descriptions, existing efforts vary \emph{which telemetry exists} or \emph{how complete it is}. To our knowledge, none systematically compares attacker-chosen deletion strategies of differing knowledge across reconstruction methods; this reflects a limited literature search and is not a claim to be the first or most comprehensive study.

\subsection{Positioning}
Table~\ref{tab:position} summarises our reading of the cited descriptions.
\begin{table}[ht]
\centering\small
\caption{Positioning of this work against related lines of research (based on the cited abstracts and descriptions).}
\label{tab:position}
\begin{tabular}{p{3.3cm}p{4.4cm}p{3.1cm}p{3.0cm}}
\toprule
Line of work & Question asked & Loss chosen by an adversary? & Measures reconstruction? \\
\midrule
Log reduction \citep{lee2013loggc,xu2016fidelity,hossain2018compaction,michael2020forensic,inam2022faust} & What does designed reduction preserve? & No & Partly (validity metrics) \\
Tamper-evident logging \citep{schneier1999secure,paccagnella2020custos} & Can loss be detected? & Attacker considered, damage not measured & No \\
Evasion of detectors \citep{goyal2023mimicry,mukherjee2023provninja,goyal2024rcaid} & Can the detector be fooled? & Yes, by adding or changing events & No (detection) \\
Provenance gaps \citep{improv2026,sheragent2026} & What is missing and can it be recovered? & Includes removal (taxonomy) & Recovery or classification \\
Artefact manipulation \citep{cafe2026} & Can manipulation be exposed? & Yes & Claim support, not timelines \\
Telemetry benchmarks \citep{aptinvestbench2026} & Is investigation robust to telemetry changes? & Not stated in the abstract & Yes (agent success) \\
\textbf{This work} & How much can an attacker destroy as a function of knowledge? & Yes, knowledge ladder & Yes (structure, timeline, techniques) \\
\bottomrule
\end{tabular}
\end{table}

\section{Threat Model and Problem Formulation}\label{sec:model}
\paragraph{Setting.} An episode is a period of attacker activity on one host, together with the surrounding activity on that host. Its evidence is a set $E$ of records, of which $A\subseteq E$ were produced by the attacker. A reconstruction method $M$ takes a subset $E'\subseteq E$ and a seed $s$ (the known compromised starting process) and outputs $\rho=(N,L,\tau)$: the recovered attacker processes $N$, the causal links $L$ from parent to child, and the creation times $\tau$. The ground truth $\rho^*$ is defined in Section~\ref{sec:truth}.

\paragraph{Adversary.} The attacker has compromised the endpoint, knows its own activity, and can delete host-local records up to a bounded budget (defined below). The dataset contains only endpoint-collected evidence, so independent telemetry beyond the attacker's reach cannot be modelled (Section~\ref{sec:threats}).

\paragraph{Knowledge ladder.} We define four deletion strategies according to what the attacker knows.
\begin{itemize}
\item \textbf{K0, random loss.} Deletes units uniformly at random from $E$.
\item \textbf{K1, trace-aware.} Knows $A$ and deletes units of $A$ uniformly at random, falling back to random non-attacker units if the budget exceeds $|A|$.
\item \textbf{K2, value-aware (method-agnostic).} Knows $A$ and a generic value score, and deletes the units of $A$ with the highest scores first. The score is 2 for process-creation records, plus 1 if the record is not duplicated within the attacker's evidence, plus 0.5 for network or DNS records. This is one specified heuristic, so its small effect should not be read as a general statement about the value of evidence.
\item \textbf{K3, white-box (oracle upper bound).} Knows the method $M$ and can query its quality on the intact episode, including the attacker-labelled records. This is an idealised upper bound on what an attacker could achieve, not a realistic capability: a real attacker would face uncertainty about the deployed method, limited time on the host, and constraints on which records can be deleted. \emph{One-shot} ranks attacker units by the quality drop caused by deleting each one alone (a pool of up to 300 units, stratified so that non-process events are included). \emph{Adaptive} greedy repeatedly removes the batch of 5\% of units that lowers quality most (a pool of 150 units).
\end{itemize}

\paragraph{Budgets.} A row-scale budget $b$ removes $\lceil b|E|\rceil$ units and an attacker-scale budget $b$ removes $\lceil b|A|\rceil$ units, for $b\in\{0.05,0.10,0.20,0.30,0.40,0.50\}$. Random loss (K0) is defined on the row scale only. Because attacker records make up a large share of each episode, K1 to K3 can erase all attacker evidence once the row-scale budget exceeds that share. We therefore treat the attacker scale as the main basis for conclusions about attacker knowledge, and report the row scale as a complementary, practically motivated view.

\paragraph{Quality and resilience.} Let $Q(\rho,\rho^*)$ be a summary of node F1, link F1 and timeline accuracy (Section~\ref{sec:metrics}). Resilience under strategy $\sigma$ with deleted set $D_{\sigma,b}$ is
\begin{equation}
\mathrm{RR}_M(\sigma,b)=\frac{Q\big(M(E\setminus D_{\sigma,b})\big)}{Q\big(M(E)\big)},\qquad
\mathrm{AURC}_M(\sigma)=\frac{1}{b_{\max}}\int_{0}^{b_{\max}}\mathrm{RR}_M(\sigma,b)\,db,
\end{equation}
computed by the trapezoid rule with $b_{\max}=0.30$ as the primary range. $\mathrm{AURC}=1$ means no degradation.

\section{Dataset and Experimental Setup}\label{sec:setup}
\subsection{Dataset}
Windows-APT 2025 \citep{mozaffari2026windowsapt,mozaffari2025mendeley} contains 36 APT-inspired scenarios generated with the MITRE Caldera framework \citep{caldera} in a controlled Windows~10 environment. Host activity is captured by Wazuh \citep{wazuh} and Sysmon \citep{sysmon} and mapped to MITRE ATT\&CK \citep{strom2018attack}. The package holds per-period logs, a combined log and supplementary files (a scenario manifest, a validation summary and a row-to-scenario mapping), and is released under a CC BY 4.0 licence. We used the combined log, which has 102,011 alert records (about 248\,MB). In our audit, Sysmon records make up 56.5\% of the rows, application events 22.6\%, system events 5.9\%, security events 3.8\% and non-Windows alerts 11.2\%. There are 20,814 Sysmon process-creation records, 91.3\% of which have their parent present, whereas network-connection events are rare (467 rows). The records are highly redundant: 77.8\% repeat an earlier record on host, event identifier, image, command lines and target file, and 33.8\% of command lines occur on more than one host. About 62\% of the rows carry ATT\&CK labels derived from Wazuh rules (45 distinct techniques, 153 rule identifiers). Inspection of sample records showed that these labels are detection output and not independent ground truth. The mapping file assigns rows to candidate scenarios probabilistically, but 88\% of rows have only weak attribution (373 rows have a unique match), so we did not use scenario labels for ground truth or for splitting.

\subsection{Label hygiene}
Methods receive only parsed Sysmon and Windows fields: process and parent GUIDs, image, command line, logon identifier, integrity level, user, file and image-load paths, DNS query names, hashes and event time. The Wazuh rule fields, the Sysmon rule name, the message text and all ATT\&CK labels are withheld, because they could leak label information. ATT\&CK labels are used only to score technique and tactic coverage. Paths and command lines were normalised by decoding escape sequences and folding case.

\subsection{Episodes}
We identified the Caldera agent from its launch pattern in command lines (109 agent roots, none nested inside another). Roots whose padded windows overlapped on the same host were merged into 58 clusters, each covering the attacker's activity plus 600 seconds of surrounding same-host context. We discarded episodes with fewer than eight attacker processes (6 cases) or more than 8,000 records (1 case), which left \textbf{51 episodes} from 14 source files, with between 46 and 7,619 records each. A preliminary configuration with 120 seconds of padding gave very similar conclusions (Section~\ref{sec:sens}).

\subsection{Ground truth}\label{sec:truth}
The ground truth is the attacker's process tree: the descendants of the agent, as observed through the parent--child links in Sysmon process-creation records, together with node creation times. Because the telemetry does not capture every process, this observed lineage can undercount attacker activity, and precision figures for inference-based methods are therefore lower bounds. For timeline scoring we sample up to 400 attacker processes per episode.

\subsection{Reconstruction methods}
All methods receive the known compromised agent as the seed.
\begin{itemize}
\item \textbf{M1, rules and correlation.} Flags direct children of the agent by indicator, then extends through records in the same logon session whose parent identity (image and command line) matches an already flagged process within 60 seconds. It performs no graph traversal and uses only process-creation records.
\item \textbf{M2, provenance graph.} Forward-tracks from the seed over surviving parent--child links, repairs gaps by matching parents with the identity of recovered attacker processes, and attaches orphan actors (processes whose own creation record is gone) by image and 60-second time proximity. A repair-free variant is evaluated separately.
\item \textbf{M3, learned.} A histogram gradient-boosting classifier \citep{friedman2001gbm,ke2017lightgbm,pedregosa2011sklearn} over 84 record-local features (event type, path flags, image and parent-image vocabulary codes, command-line length, tokens and keyword flags, integrity level, user type, file and DNS indicators). It is trained with balanced sample weights in four folds grouped by source file, so every episode is scored out of fold. Out-of-fold record-level precision is 0.992 and recall 0.911.
\end{itemize}
For all three methods, the link of a recovered process is read from the parent identifier stored in its process-creation record; only M2 can additionally recover a link for a process whose own record was lost, through repair. M3 performs no inference over links.

\subsection{Metrics}\label{sec:metrics}
Node F1 and link F1 compare the recovered attacker processes and parent--child links with the ground truth. \emph{Timeline accuracy} is the share of true process pairs with distinct creation times that are ordered correctly; a pair counts as wrong if either process is not recovered. \emph{Ordering accuracy among recovered processes} restricts the same calculation to pairs in which both processes are recovered. \emph{Technique and tactic coverage} are the shares of true technique and tactic labels carried by at least one surviving record that the method attributes to the attacker; the labels are never method input.

We treat node F1, link F1, timeline accuracy, ordering accuracy among recovered processes, and technique and tactic coverage as the primary outcomes, because they measure different properties and can fail differently. Quality $Q$ is a convenient summary: the unweighted mean of node F1, link F1 and timeline accuracy. The equal weights are a simple default without theoretical justification, so conclusions should be read from the individual components (Section~\ref{sec:weights} checks their sensitivity to the weights). Because a link is recovered whenever its child's process-creation record survives and is attributed to the attacker, link F1 closely tracks node F1 (it is identical for M1 and M2 on intact evidence) and is not independent evidence; including it in $Q$ therefore weights node recovery more heavily than the other components. Timeline accuracy also falls partly by construction, since a pair is lost whenever either node is lost.

\subsection{Statistics}
Seeds are averaged within each episode. Episodes from the same source file are not independent, so all confidence intervals, and the conclusions drawn from them, use a cluster bootstrap that resamples the 14 source files \citep{efron1979,field2007cluster}, with leave-one-file-out intervals as a sensitivity check. Paired Wilcoxon signed-rank tests \citep{wilcoxon1945} with Holm correction \citep{holm1979} were computed at the episode level only as a descriptive complement; because they treat episodes as independent they are anti-conservative, and we do not base conclusions on them. Differences are reported as effect sizes. Random strategies use 10 seeds and white-box strategies 3 (only the filler part is random). The pipeline is written in Python with a fixed base seed, and the full run took about 2.5 minutes on a laptop-class machine.

\section{Results}\label{sec:results}
\subsection{Baseline reconstruction with complete evidence}
\begin{table}[ht]
\centering\small
\caption{Baseline quality with complete evidence (mean over 51 episodes).}
\label{tab:baseline}
\begin{tabular}{lccccccccc}
\toprule
Method & Node P & Node R & Node F1 & Link F1 & Timeline & Order & Tech. & Tactic & $Q$ \\
\midrule
M1 rules & 0.999 & 0.848 & 0.916 & 0.916 & 0.719 & 1.000 & 0.838 & 0.983 & 0.850 \\
M2 graph & 0.911 & 1.000 & 0.952 & 0.952 & 1.000 & 1.000 & 1.000 & 1.000 & 0.968 \\
M3 learned & 0.983 & 1.000 & 0.991 & 0.998 & 0.999 & 1.000 & 1.000 & 1.000 & 0.996 \\
\bottomrule
\end{tabular}
\end{table}
The rule-based method (M1) has a node recall of 0.848. The graph method (M2) reaches a recall of 1.000 but a precision of 0.911, because its repairs add processes that are consistent with the attacker but absent from the observed-lineage truth; the variant without repair scores 1.000 on precision, recall and quality. The graph method's perfect timeline does not show that it is superior: its truth is defined by the same links it follows, so only its resilience is informative. Ordering among recovered processes is perfect for all three methods.

\subsection{RQ1: degradation under random loss}
\begin{figure}[ht]
\centering
\includegraphics[width=\textwidth]{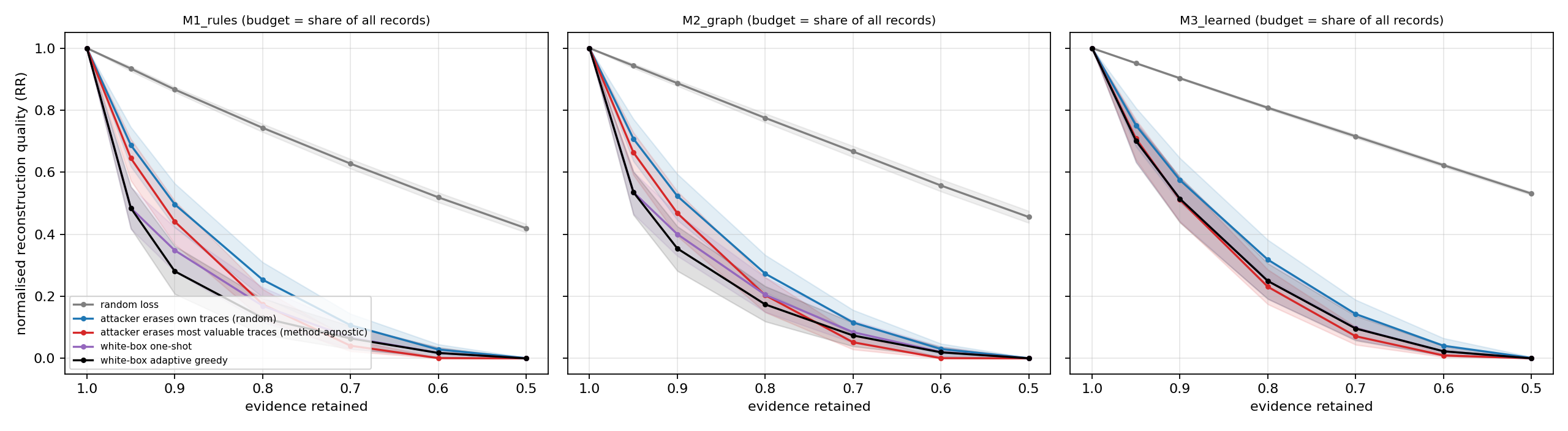}\\[2pt]
\includegraphics[width=\textwidth]{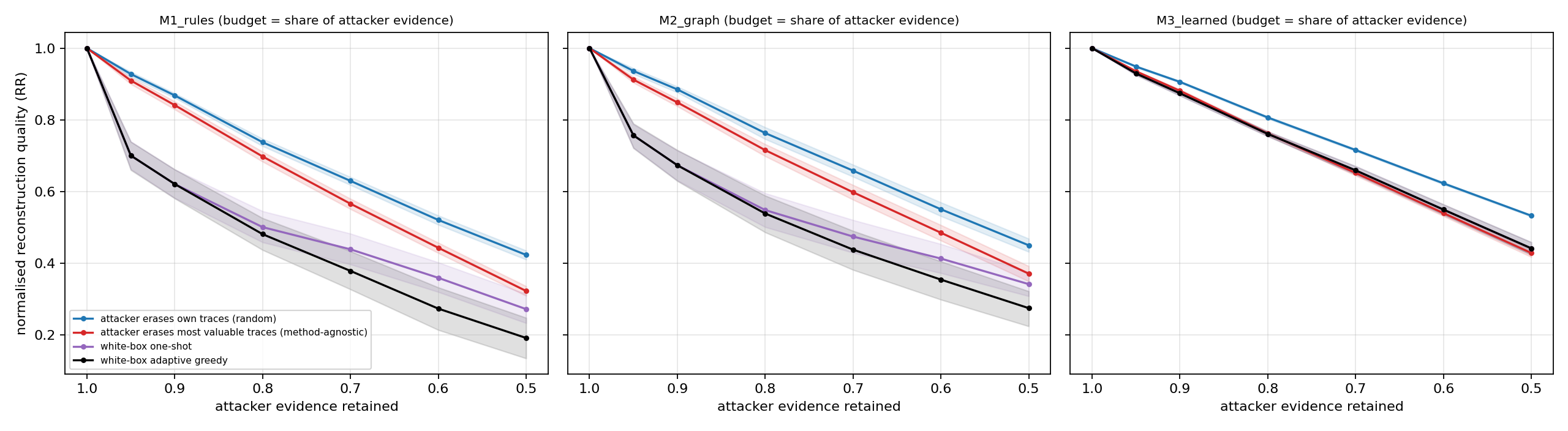}
\caption{Normalised reconstruction quality versus evidence retained, for five deletion strategies and three methods. Top: budget as a share of all records. Bottom: budget as a share of the attacker's own evidence. Bands are 95\% episode-level bootstrap intervals; Table~\ref{tab:cluster} gives the more conservative source-file intervals.}
\label{fig:curves}
\end{figure}

Quality falls roughly in proportion to the evidence removed (Figure~\ref{fig:curves}). With 50\% of the evidence removed at random, normalised quality is 0.419 for the rules (95\% CI 0.406--0.433), 0.456 for the graph method (0.437--0.475) and 0.531 for the learned method (0.526--0.536). There is no sudden drop, and the order of the methods stays the same at every budget. The AURC under random loss is 0.808, 0.832 and 0.856 for the rule-based, graph and learned methods respectively.

\subsection{RQ2: structure versus technique}
\begin{figure}[ht]
\centering
\includegraphics[width=\textwidth]{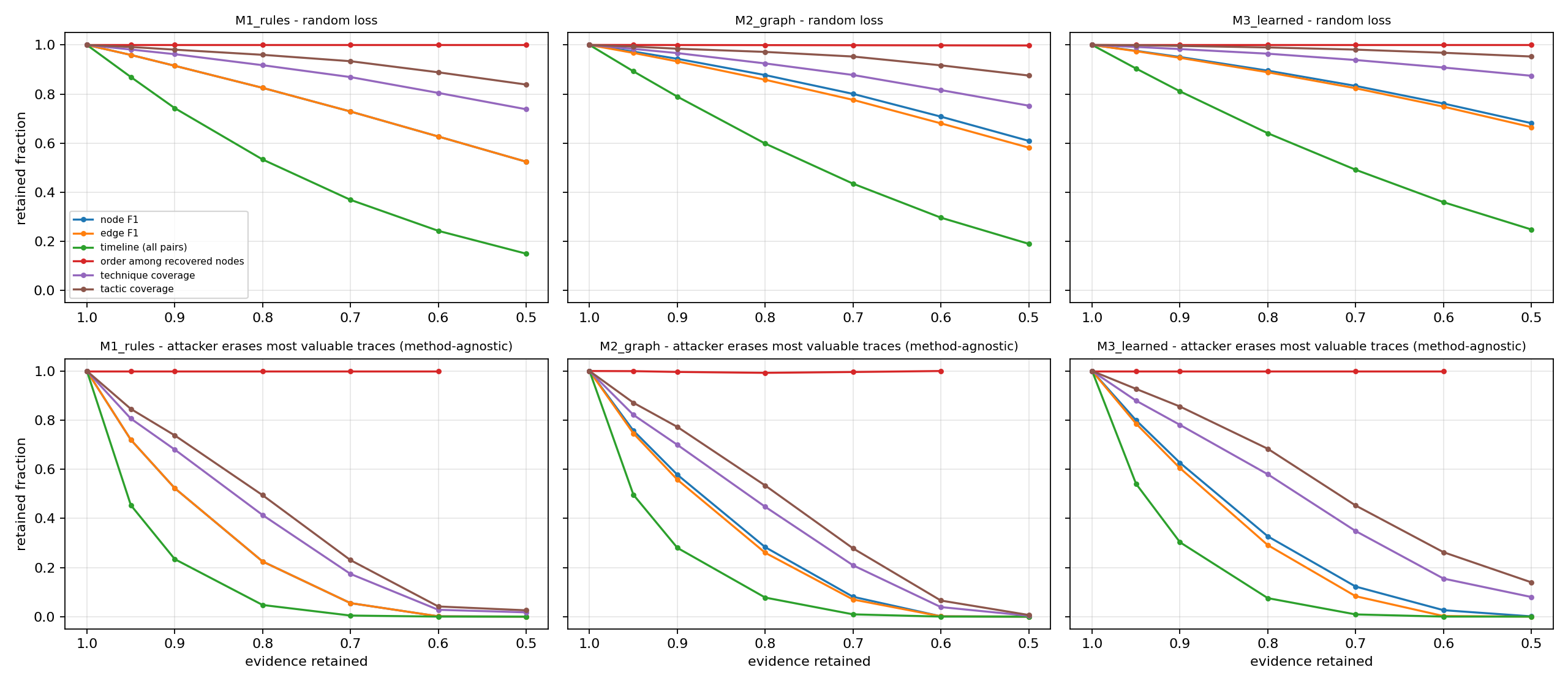}
\caption{Retained fraction of each quality component under random loss (top) and the value-aware attacker (bottom). Ordering accuracy among recovered processes is undefined once fewer than two processes are recovered, so that line ends there.}
\label{fig:components}
\end{figure}

\begin{table}[ht]
\centering\small
\caption{Retained fraction of each component at 20\% loss.}
\label{tab:components}
\begin{tabular}{llccccccc}
\toprule
Strategy (scale) & Method & Node F1 & Link F1 & Timeline & Order & Tech. & Tactic \\
\midrule
K0 random (row) & M1 & 0.825 & 0.825 & 0.534 & 1.000 & 0.918 & 0.960 \\
 & M2 & 0.877 & 0.858 & 0.598 & 0.999 & 0.925 & 0.972 \\
 & M3 & 0.895 & 0.889 & 0.641 & 1.000 & 0.964 & 0.990 \\
\midrule
K2 value-aware (attacker) & M1 & 0.790 & 0.790 & 0.459 & 1.000 & 0.894 & 0.950 \\
 & M2 & 0.831 & 0.816 & 0.509 & 1.000 & 0.899 & 0.960 \\
 & M3 & 0.866 & 0.858 & 0.562 & 1.000 & 0.951 & 0.986 \\
\bottomrule
\end{tabular}
\end{table}
Technique and tactic coverage retain far more than the timeline does. At 20\% loss, the gap between technique retention and timeline retention is 0.384 (95\% CI 0.364--0.405), 0.326 (0.303--0.350) and 0.324 (0.314--0.336) under random loss, and 0.435 (0.411--0.459), 0.390 (0.362--0.421) and 0.389 (0.372--0.404) under the value-aware attacker on the attacker scale (strategies are defined in Section~\ref{sec:model}; see Figure~\ref{fig:components}). This pattern is not unconditional: when an informed attacker can erase most of the attacker's evidence (the row-scale strategies in Figure~\ref{fig:curves}), technique coverage also collapses. Part of the timeline loss is mechanical, because a pair of events is lost whenever either event is lost. But ordering among the recovered processes is almost never wrong (retention of at least 0.994), so the loss comes from missing events and not from mis-ordering.

\subsection{RQ3: what the attacker needs to know}
\begin{figure}[ht]
\centering
\includegraphics[width=0.78\textwidth]{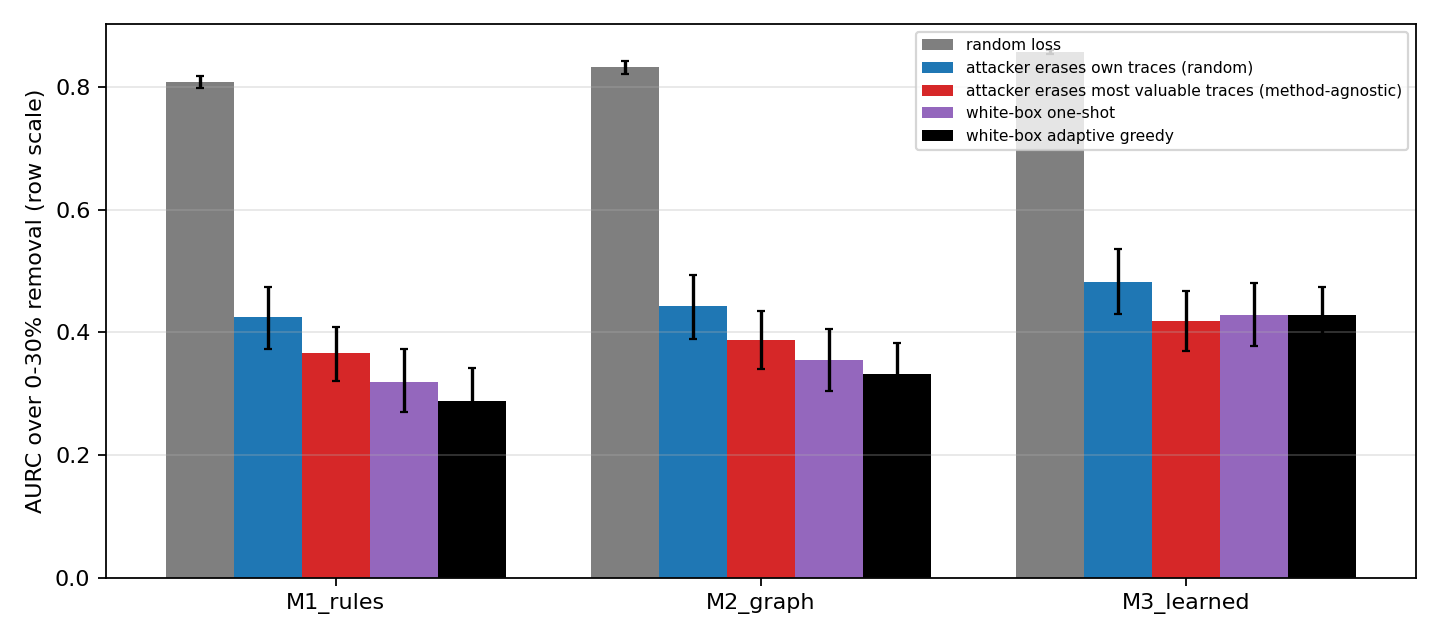}\\[2pt]
\includegraphics[width=0.78\textwidth]{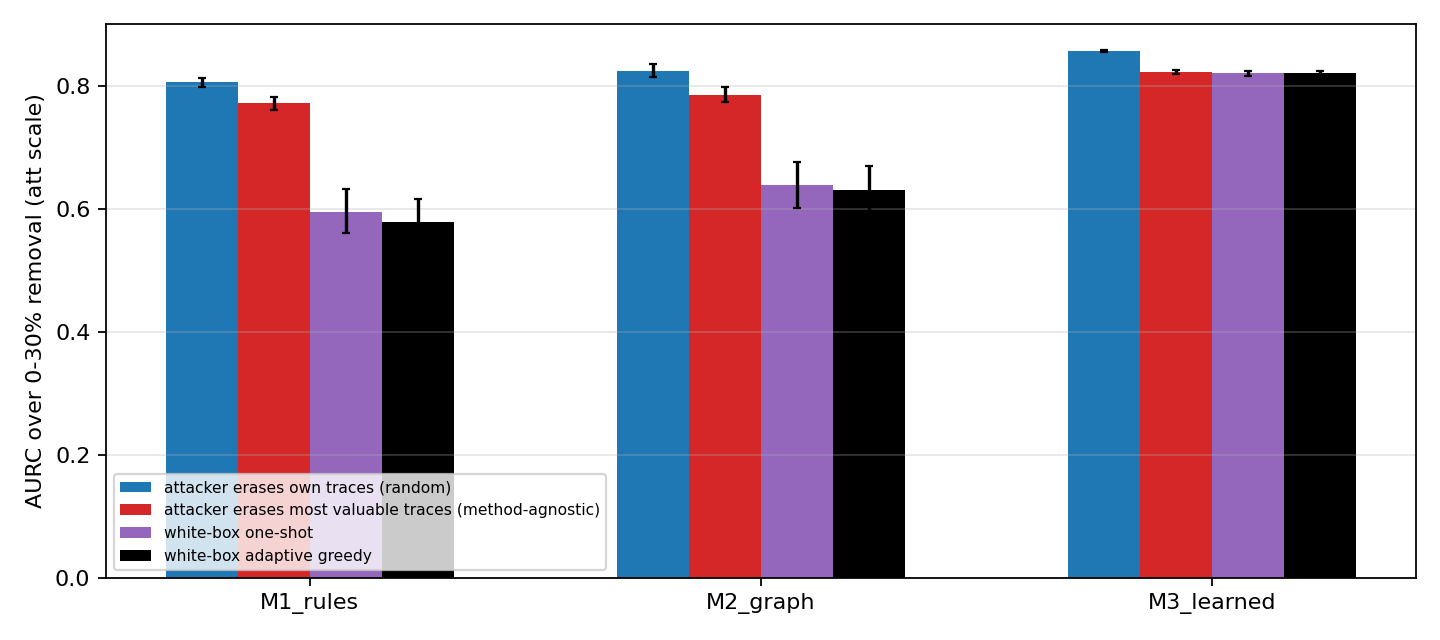}
\caption{AURC over 0--30\% removal by strategy and method. Top: row scale. Bottom: attacker scale. Error bars are episode-level bootstrap intervals.}
\label{fig:aurc}
\end{figure}

Conclusions about attacker knowledge rest on the attacker-scale rows of Table~\ref{tab:aurc}; the row-scale rows give a complementary view.
\begin{table}[ht]
\centering\small
\caption{AURC over 0--30\% removal (1 = no degradation). Random loss (K0) is defined on the row scale only.}
\label{tab:aurc}
\begin{tabular}{llccc}
\toprule
Strategy & Scale & M1 rules & M2 graph & M3 learned \\
\midrule
K0 random & row & 0.808 & 0.832 & 0.856 \\
K1 trace-aware & row & 0.424 & 0.442 & 0.482 \\
K2 value-aware & row & 0.366 & 0.388 & 0.418 \\
K3 one-shot & row & 0.319 & 0.355 & 0.428 \\
K3 adaptive & row & 0.289 & 0.331 & 0.428 \\
\midrule
K1 trace-aware & attacker & 0.806 & 0.825 & 0.856 \\
K2 value-aware & attacker & 0.772 & 0.785 & 0.822 \\
K3 one-shot & attacker & 0.595 & 0.639 & 0.820 \\
K3 adaptive & attacker & 0.578 & 0.630 & 0.820 \\
\bottomrule
\end{tabular}
\end{table}
On the row scale, trace-aware deletion roughly halves the AURC relative to random loss. This gap is largely mechanical: attacker records are a large share of each episode, so any strategy that targets them removes far more attacker evidence per deleted record. The attacker-scale rows remove this effect. There, trace-aware deletion costs the defender almost nothing beyond random loss, value-aware ranking adds a small further cost, and the oracle white-box attacker adds a large cost for the rule-based and graph methods but none for the learned classifier (Figure~\ref{fig:aurc}).

\begin{table}[ht]
\centering\small
\caption{Cluster-bootstrap results, attacker scale (14 source files, 51 episodes; 95\% CI in parentheses).}
\label{tab:cluster}
\begin{tabular}{lccc}
\toprule
Quantity & M1 rules & M2 graph & M3 learned \\
\midrule
AURC, K1 trace-aware & 0.806 (0.798, 0.812) & 0.825 (0.811, 0.839) & 0.856 (0.854, 0.858) \\
AURC, K2 value-aware & 0.772 (0.761, 0.781) & 0.785 (0.772, 0.799) & 0.822 (0.819, 0.825) \\
AURC, K3 one-shot & 0.595 (0.551, 0.646) & 0.639 (0.593, 0.691) & 0.820 (0.817, 0.823) \\
AURC, K3 adaptive & 0.578 (0.535, 0.630) & 0.630 (0.583, 0.682) & 0.820 (0.817, 0.823) \\
K2 $-$ K1 & $-$0.034 ($-$0.044, $-$0.026) & $-$0.039 ($-$0.047, $-$0.033) & $-$0.034 ($-$0.038, $-$0.030) \\
K3 one-shot $-$ K2 & $-$0.177 ($-$0.215, $-$0.134) & $-$0.146 ($-$0.181, $-$0.108) & $-$0.002 ($-$0.003, 0.000) \\
K3 adaptive $-$ K2 & $-$0.194 ($-$0.231, $-$0.146) & $-$0.156 ($-$0.192, $-$0.116) & $-$0.002 ($-$0.003, 0.000) \\
\bottomrule
\end{tabular}
\end{table}
The leave-one-file-out ranges are narrow (for the value-aware effect they run from $-$0.031 to $-$0.041), so no single source file drives these results. Two points stand out. First, with this particular score, value-awareness costs the defender only 3 to 4 AURC points for every method. Second, the oracle white-box attacker costs the rule-based and graph methods 15 to 19 points, but its effect on the learned classifier is indistinguishable from zero. The classifier decides each record independently, so there are no interactions between records to exploit; this holds for the present dataset and may not hold elsewhere. Adaptive search adds at most 2 points to one-shot ranking.

\paragraph{Transfer.} Attacks tailored to one method transfer partially to the others (Table~\ref{tab:transfer}). With 20\% of the attacker's evidence removed, an attack tailored to the rules leaves graph quality at 0.595, whereas an attack tailored to the graph method leaves it at 0.548. The learned method stays near 0.76 whichever attack is used.
\begin{table}[ht]
\centering\small
\caption{Transfer of one-shot white-box attacks (normalised quality with 20\% of the attacker's evidence removed; lower means more damage).}
\label{tab:transfer}
\begin{tabular}{lccc}
\toprule
Attack tailored to & Evaluated on M1 & Evaluated on M2 & Evaluated on M3 \\
\midrule
M1 rules & 0.500 & 0.595 & 0.762 \\
M2 graph & 0.574 & 0.548 & 0.764 \\
M3 learned & 0.698 & 0.726 & 0.760 \\
\bottomrule
\end{tabular}
\end{table}

\subsection{RQ4: which evidence is critical}
Process-creation records make up the large majority of attacker records (83\% in the 120-second configuration) and dominate structural quality. Deleting a single process-creation record lowers quality by 0.007 to 0.009 on average, whereas deleting a single file-creation (2,117 units), image-load (55), network (28) or registry (4) record has no effect, so no single record is essential. The top 10\% of records account for 34\% of the total loss for the rules, 33\% for the graph method and 13\% for the learned method (Gini coefficients 0.51, 0.49 and 0.22). The methods agree only partly on which records matter: the mean per-episode Spearman correlation is 0.58 (rules and graph), 0.65 (rules and learned) and 0.69 (graph and learned), and the mean overlap of top-decile sets is 0.44, 0.30 and 0.32. The zero effect of non-process records applies to structural recovery in this dataset, where several categories contain very few records, and should not be extended to other investigative tasks.

\begin{figure}[ht]
\centering
\includegraphics[width=0.85\textwidth]{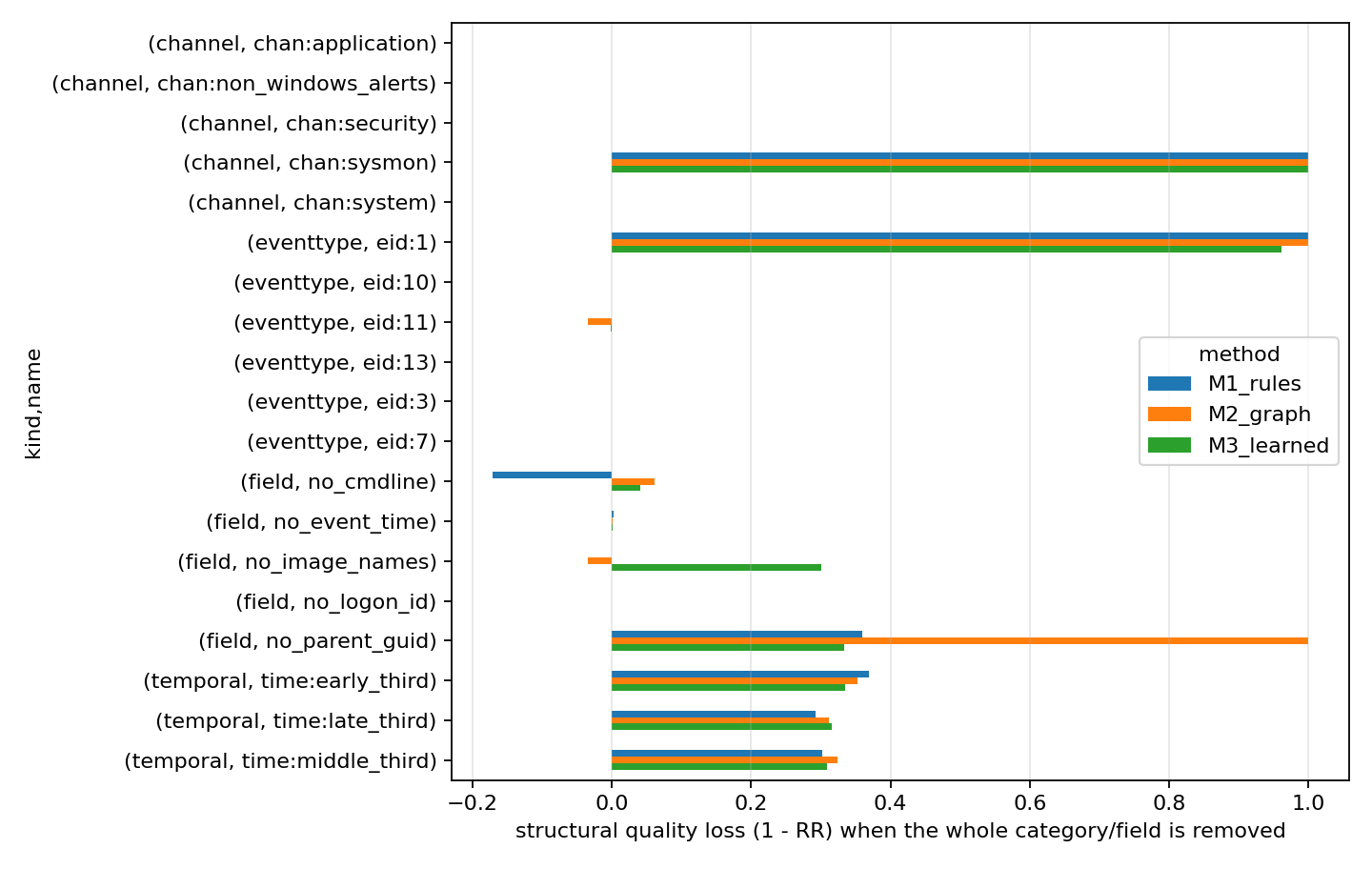}
\caption{Structural quality loss ($1-$RR) when a whole category or field is removed.}
\label{fig:category}
\end{figure}

\begin{table}[ht]
\centering\small
\setlength{\tabcolsep}{3.5pt}
\caption{Retained quality when whole categories or fields are removed, for each method (M1 rules, M2 graph, M3 learned). Values above 1.00 mean that removal improved the method relative to its intact baseline. Removing the application, system, security or non-Windows channels, or registry or process-access events, left every measure essentially unchanged; removing network or image-load events lowered technique coverage by at most about 5 points.}
\label{tab:category}
\resizebox{\textwidth}{!}{%
\begin{tabular}{lccccccccc}
\toprule
 & \multicolumn{3}{c}{Structural $Q$} & \multicolumn{3}{c}{Technique coverage} & \multicolumn{3}{c}{Tactic coverage} \\
\cmidrule(lr){2-4}\cmidrule(lr){5-7}\cmidrule(lr){8-10}
Removed & M1 & M2 & M3 & M1 & M2 & M3 & M1 & M2 & M3 \\
\midrule
Sysmon channel & 0.00 & 0.00 & 0.00 & 0.00 & 0.00 & 0.00 & 0.00 & 0.00 & 0.00 \\
Process creation (event 1) & 0.00 & 0.00 & 0.04 & 0.00 & 0.14 & 0.29 & 0.00 & 0.23 & 0.45 \\
File creation (event 11) & 1.00 & 1.03 & 1.00 & 0.77 & 0.91 & 0.91 & 0.80 & 0.88 & 0.88 \\
Parent links (field) & 0.64 & 0.00 & 0.67 & 1.00 & 0.14 & 1.00 & 1.00 & 0.23 & 1.00 \\
Image names (field) & 1.00 & 1.03 & 0.70 & 1.00 & 1.00 & 0.79 & 1.00 & 1.00 & 0.94 \\
Command lines (field) & 1.17 & 0.94 & 0.96 & 1.21 & 1.00 & 1.00 & 1.02 & 1.00 & 1.00 \\
Event time, logon ID (fields) & \multicolumn{9}{c}{approximately 1.00 for all methods and measures} \\
\bottomrule
\end{tabular}}
\end{table}
Three patterns emerge. First, the value of evidence depends on the question: file-creation records are worthless for structure but matter for technique coverage. Second, field dependence is method specific: removing parent links destroys the graph method but not the other two, whereas removing image names mainly hurts the learned method. Third, removing command lines slightly improves the rule-based method (1.17), which is consistent with brittle command-line matching (explained below). Removing any one third of the attacker timeline leaves 0.63 to 0.71 of structural quality, roughly proportional, and the early third is slightly more damaging for all three methods (Figure~\ref{fig:category}).

Because RR is a ratio to a method's own intact baseline, values above 1.00 mean that removal improved the method; they do not mean that the evidence was harmful. For M2, file-creation records and image names feed the repair step that attaches orphan processes, and removing them disables repairs that add processes absent from the observed-lineage truth (baseline precision 0.911). For M1, removing command lines reduces its identity matching to image names, which flags more processes and raises recall (baseline 0.848) and coverage. These explanations follow from how the algorithms work and were not tested separately.

\paragraph{Per-tactic resilience.} Resilience also varies across attack stages (Table~\ref{tab:tactic}). Under random loss at 20\%, execution is fully retained by every method and all tactics except two stay at 0.97 or higher; the weak points are credential access (0.83, 0.89, 0.83) and lateral movement (0.80, 0.89, 0.95). Under the informed attacker on the attacker scale, credential access falls to 0.41, 0.57 and 0.41, while lateral movement stays at 0.82, 0.91 and 1.00 and every other tactic stays at 0.95 or higher. On the row scale, credential access is again the most fragile tactic for all three methods (0.27, 0.43, 0.27), and lateral movement is fragile for the rules (0.33) but not for the learned method (0.81). A plausible explanation is that tactics supported by few records are easier to erase, but we did not count the records supporting each tactic, so this remains a hypothesis. Tactic labels are rule derived, and a tactic counts as recovered if at least one attributed record survives.
\begin{table}[ht]
\centering\small
\setlength{\tabcolsep}{3.5pt}
\caption{Retained tactic coverage at 20\% loss for each method (M1 rules, M2 graph, M3 learned). Higher is better; 1.00 means the tactic is fully recovered.}
\label{tab:tactic}
\resizebox{\textwidth}{!}{%
\begin{tabular}{lccccccccc}
\toprule
 & \multicolumn{3}{c}{Random loss (row scale)} & \multicolumn{3}{c}{Informed attacker (attacker scale)} & \multicolumn{3}{c}{Informed attacker (row scale)} \\
\cmidrule(lr){2-4}\cmidrule(lr){5-7}\cmidrule(lr){8-10}
Tactic & M1 & M2 & M3 & M1 & M2 & M3 & M1 & M2 & M3 \\
\midrule
Command and Control & .97 & .99 & .99 & .98 & .99 & 1.00 & .59 & .67 & .87 \\
Credential Access & .83 & .89 & .83 & .41 & .57 & .41 & .27 & .43 & .27 \\
Defense Evasion & .99 & .99 & 1.00 & .99 & .99 & 1.00 & .57 & .55 & .63 \\
Discovery & .98 & .98 & .99 & .98 & .97 & .99 & .52 & .53 & .67 \\
Execution & 1.00 & 1.00 & 1.00 & 1.00 & 1.00 & 1.00 & .62 & .65 & .75 \\
Lateral Movement & .80 & .89 & .95 & .82 & .91 & 1.00 & .33 & .59 & .81 \\
Persistence & .97 & .97 & 1.00 & .95 & .95 & 1.00 & .46 & .47 & .66 \\
Privilege Escalation & .97 & .97 & 1.00 & .95 & .95 & 1.00 & .46 & .47 & .67 \\
\bottomrule
\end{tabular}}
\end{table}
\begin{figure}[ht]
\centering
\includegraphics[width=\textwidth]{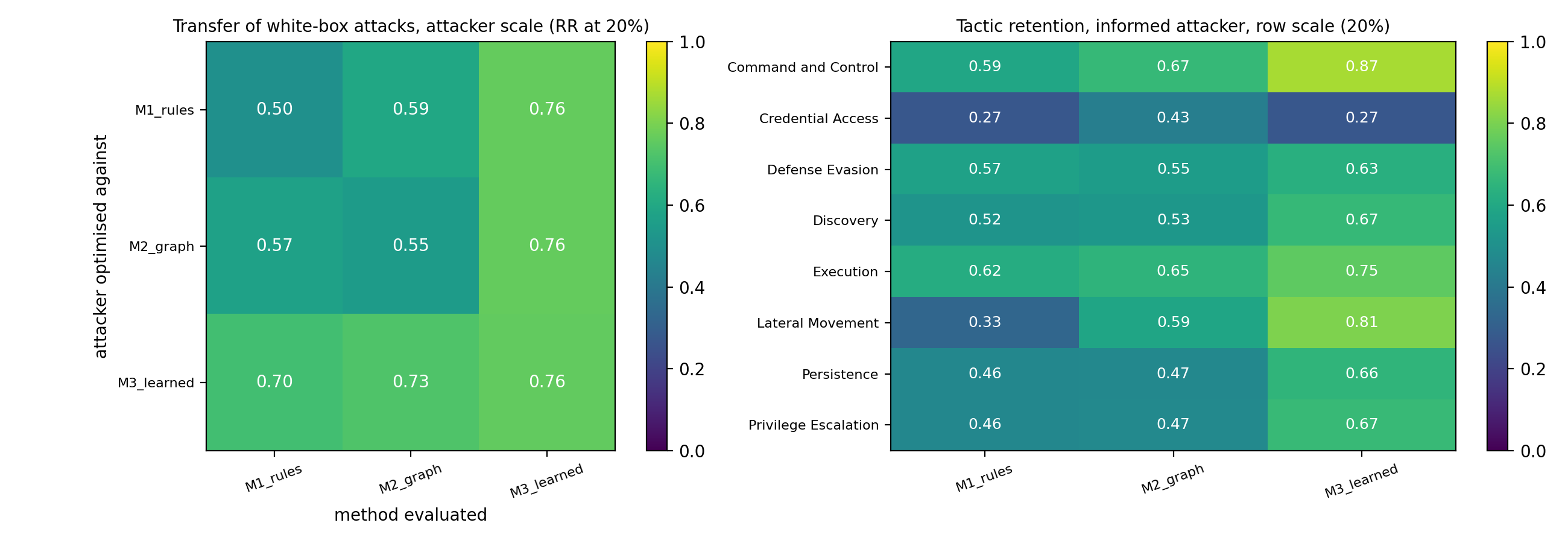}
\caption{Left: transfer of one-shot white-box attacks (normalised quality with 20\% of the attacker's evidence removed; lower means more damage). Right: retained tactic coverage under the informed attacker (row scale, 20\%).}
\label{fig:transfer}
\end{figure}

\subsection{Gap repair}
\begin{table}[ht]
\centering\small
\caption{Graph method with and without gap repair under random loss (absolute quality). Episode-level $p$-values treat episodes as independent and are anti-conservative; they are shown only descriptively, and conclusions rest on the cluster-bootstrap interval given in the text.}
\label{tab:repair}
\begin{tabular}{lcccc}
\toprule
Budget & With repair & Without repair & Difference & Episode-level $p$ (Holm) \\
\midrule
5\% & 0.911 & 0.920 & $-$0.008 & 0.033 \\
10\% & 0.856 & 0.846 & +0.010 & 0.066 \\
20\% & 0.745 & 0.705 & +0.039 & $<$0.001 \\
30\% & 0.639 & 0.587 & +0.052 & $<$0.001 \\
40\% & 0.541 & 0.484 & +0.056 & $<$0.001 \\
50\% & 0.442 & 0.388 & +0.054 & $<$0.001 \\
\bottomrule
\end{tabular}
\end{table}
Repair has a small cost on undamaged evidence (quality 0.968 against 1.000) and a slight cost at 5\% loss, but it pays off once loss reaches about 20\%. At 20\% the cluster-bootstrap difference is +0.039 (95\% CI 0.029--0.049), and the leave-one-file-out range is 0.037--0.042. Repair exploits the redundancy of repeated process identities within an episode. We have not tested whether the crossover near 20\% holds on other datasets or under other deletion strategies.

\subsection{Ablation: parent-command-line features of the learned method}
The learned method's features include keyword and length flags on the parent command line, and the agent's launch string appears there for the agent's direct children. To check whether this inflates the baseline, we retrained the classifier without all 20 parent-command-line features and repeated the evaluation (Table~\ref{tab:ablation}). Precision, recall, baseline quality, resilience at 50\% random loss and both AURC summaries changed by no more than 0.002 (the 50\% figure uses 5 seeds, so it differs slightly from the 10-seed main run). The learned method's near-perfect baseline therefore does not depend on this feature family, although the ablation does not show that the classifier generalises to other campaigns or hosts.
\begin{table}[ht]
\centering\small
\caption{Learned method with and without parent-command-line features.}
\label{tab:ablation}
\resizebox{\linewidth}{!}{%
\begin{tabular}{lcccccc}
\toprule
Features & Precision & Recall & Baseline $Q$ & RR at 50\% random & AURC random (row) & AURC value-aware (att.) \\
\midrule
All 84 & 0.992 & 0.911 & 0.996 & 0.537 & 0.856 & 0.822 \\
Without parent-cmd (64) & 0.990 & 0.910 & 0.995 & 0.537 & 0.856 & 0.822 \\
\bottomrule
\end{tabular}}
\end{table}

\subsection{Sensitivity of the quality summary to its weights}\label{sec:weights}
Quality $Q$ weights node F1, link F1 and timeline accuracy equally, and link F1 closely tracks node F1. To check that conclusions do not depend on this choice, we recomputed retained quality at 20\% loss under other weightings (Table~\ref{tab:weights}). The retained fraction of a weighted sum is a weighted mean of the component retentions in Table~\ref{tab:components}, with weights proportional to each component's weight times its intact-evidence value (Table~\ref{tab:baseline}); the equal-weight row reproduces the retained quality computed by our pipeline. The order of the methods (learned, then graph, then rules) is the same under every weighting. Retention depends mainly on how much weight the timeline receives: it is lowest when only the timeline is scored (0.46--0.64) and highest when only nodes are scored (0.79--0.90). This check uses only the component retentions at a single budget for two strategies, and the two strategies are measured on different budget scales, so it tests the stability of the method ordering and not of strategy comparisons.
\begin{table}[ht]
\centering\small
\caption{Retained quality at 20\% loss under alternative weights on (node F1, link F1, timeline accuracy), computed from the reported component retentions.}
\label{tab:weights}
\begin{tabular}{lcccccc}
\toprule
 & \multicolumn{3}{c}{Random loss (row scale)} & \multicolumn{3}{c}{Value-aware (attacker scale)} \\
\cmidrule(lr){2-4}\cmidrule(lr){5-7}
Weights & M1 & M2 & M3 & M1 & M2 & M3 \\
\midrule
Equal (1/3, 1/3, 1/3) & 0.743 & 0.775 & 0.808 & 0.697 & 0.715 & 0.762 \\
No link (1/2, 0, 1/2) & 0.697 & 0.734 & 0.767 & 0.644 & 0.666 & 0.713 \\
Timeline-heavy (0.2, 0.2, 0.6) & 0.668 & 0.703 & 0.741 & 0.611 & 0.631 & 0.682 \\
Node-heavy (0.6, 0.2, 0.2) & 0.777 & 0.815 & 0.843 & 0.736 & 0.761 & 0.803 \\
Timeline only & 0.534 & 0.598 & 0.641 & 0.459 & 0.509 & 0.562 \\
Node only & 0.825 & 0.877 & 0.895 & 0.790 & 0.831 & 0.866 \\
\bottomrule
\end{tabular}
\end{table}

\subsection{Sensitivity to context padding}\label{sec:sens}
With 120 seconds of context padding (the first configuration, 63 episodes), results were almost the same: normalised quality at 50\% random loss was 0.420, 0.448 and 0.533, and the AURC under random loss was 0.805, 0.824 and 0.855. Increasing the padding to 600 seconds mainly reduced the attacker's share of each episode and the number of episodes retained (51 instead of 63), without changing the pattern of conclusions.

\section{Discussion}\label{sec:discussion}
\paragraph{Which conclusions survive tampering.} Technique-level conclusions are the most robust, because techniques leave redundant traces across many records, whereas timelines and causal chains depend on particular records and the links between them. An investigator facing suspected deletion should therefore trust ``which techniques were used'' much more than ``what happened in which order'', and should treat reconstructed sequences as low-confidence unless independent evidence supports them. This advice carries two caveats: coverage is scored generously (one surviving record is enough), and the technique and tactic labels are rule derived.

\paragraph{What the attacker needs to know.} Most of the damage in our experiments comes from the attacker knowing its own footprint. A generic notion of which records matter adds only a few points, and an idealised white-box attacker (an upper bound, not a realistic capability) adds substantially more only where records depend on one another. For defenders this suggests two levers: raise the cost of identifying one's own traces, for example by forwarding records to remote collectors before the attacker acts, and reduce the dependence among records so that no small set carries the structure.

\paragraph{Implications for logging.} Process-creation records with intact parent links are the backbone of structural recovery: removing them collapses structural quality for the rule-based and graph methods, while file-creation records matter mainly for technique coverage. Logging policy should therefore protect the integrity of process-creation records first, preserve parent identity in the records themselves, and keep independent copies of high-value records on a system the attacker cannot reach.

\paragraph{Implications for method design.} The graph method's repair is a trade-off: it has a small cost when all evidence is present and a clear benefit once more than about one fifth of the evidence is gone, so a system could apply repair adaptively when it detects gaps. The learned classifier resists white-box optimisation on this dataset because its decisions for different records do not influence one another. It reads each link from the parent identifier stored in the records it flags, so it cannot bridge a link whose record has been deleted, and it is fragile to the removal of parent identifiers (retained quality 0.67) and of image names (0.70). Methods should be compared under attacker-knowledge ladders and not only under random loss, because random loss understates the damage an informed deleter can do.

\paragraph{Implications for evaluation.} Structural quality, timeline accuracy and technique coverage should be reported separately, because they degrade at very different rates; node-level scores alone would miss the structural loss \citep{attackstructure2025}. Conclusions also did not depend on how the components of the quality summary were weighted (Section~\ref{sec:weights}).

\paragraph{A practical lesson for investigators.} A reconstructed timeline should not be treated as complete merely because the events it contains appear correctly ordered. In our data, ordering among the recovered events was almost never wrong even when a large share of the events was missing: at 20\% loss, ordering retention was at least 0.994 while timeline retention was between 0.46 and 0.64. A clean-looking sequence is therefore weak evidence that nothing is missing.

\section{Threats to Validity and Limitations}\label{sec:threats}
\begin{itemize}
\item \textbf{One scripted dataset.} All attacks are Caldera-emulated and fairly regular, and the learned method reaches near-perfect baseline quality, which signals easily separable behaviour. Generalisation to real intrusions is untested.
\item \textbf{Observed-lineage truth.} The truth undercounts activity under processes the telemetry never captured, so the graph method's precision (0.911) is a lower bound and its perfect timeline holds by construction.
\item \textbf{Noisy technique labels.} Technique and tactic coverage rely on rule-derived labels, and a technique counts as recovered if any one surviving attributed record carries it, which is generous.
\item \textbf{Endpoint-only evidence.} All evidence is endpoint-collected, so independent telemetry could not be modelled and deletion is unrestricted within the episode; real attackers cannot reach remote collectors.
\item \textbf{Idealised attacker.} The white-box attacker is an oracle upper bound that queries the method and uses attacker-labelled records; we did not test limited query budgets, imperfect knowledge of the method, or deletion constraints.
\item \textbf{Heuristic value score.} The K2 score is one specified heuristic and we did not compare alternatives, so its small effect does not show that value-aware deletion is generally ineffective.
\item \textbf{Composite quality score.} $Q$ uses equal weights without theoretical justification, and because link F1 closely tracks node F1, node recovery is effectively weighted more heavily. We checked alternative weightings only at 20\% loss for two strategies (Section~\ref{sec:weights}); the method ordering was unchanged, but conclusions should still be read from the individual components.
\item \textbf{Learned-method separability.} The learned method reaches near-perfect baseline quality even without parent-command-line features, so attacker records are easy to separate from background by other record-local cues in this dataset. Its baseline is therefore an upper bound, and its resilience results are specific to such regular data.
\item \textbf{Dependence and sample size.} Episodes come from 14 source files. The cluster bootstrap addresses dependence, but 14 clusters is still a small number.
\item \textbf{Budget semantics.} Row-scale budgets let attacker-aware strategies erase all attacker evidence once the budget exceeds the attacker's share, so we treat the attacker scale as primary for conclusions about attacker knowledge.
\item \textbf{Illustrative methods.} The three methods are deliberately simple, so absolute numbers should not be read as state of the art.
\end{itemize}

\section{Conclusion and Future Work}\label{sec:conclusion}
We measured how the reconstruction of APT activity degrades when an attacker chooses what to delete. In this dataset, technique-level conclusions survive heavy loss, whereas timelines and causal chains do not, and what is lost is events, not their order. Under random loss, quality falls roughly in proportion to the evidence lost, and an informed attacker's main advantage is simply that it knows its own footprint. Knowing which traces matter adds a few points; tailoring deletions to a specific method adds much more, but only where records depend on one another. Graph gap repair pays off only once loss is substantial, and the ordering of the methods does not change under alternative quality weightings. The learned classifier's resistance to optimised deletion is specific to this scripted dataset and remains untested on other campaigns or hosts. Future work should replicate the study on other datasets and scenarios, validate the results against independently documented attack traces, test realistic attackers with limited knowledge and deletion constraints, and study how independently collected telemetry, such as remote logs and network data, changes resilience when endpoint evidence is deliberately destroyed. A further follow-up is the converse question: the smallest evidence set that preserves a given reconstruction quality.

\section*{Declarations}
\paragraph{Funding.} This research received no specific funding.
\paragraph{Competing interests.} The author declares no competing interests.
\paragraph{Data and code availability.} The Windows-APT 2025 dataset is publicly available \citep{mozaffari2026windowsapt,mozaffari2025mendeley}. The analysis code and derived result tables are available at
\ifblind
  [repository link removed for blind review].
\else
  \url{https://github.com/mr-abdull/APT-Research}.
\fi
\ifblind\else
\paragraph{Author contributions (CRediT).} Mohammad Abdul Rehman: conceptualisation, methodology, software, validation, formal analysis, investigation, writing (original draft, review and editing).
\fi
\paragraph{Declaration of generative AI and AI-assisted technologies in the writing process.} During the preparation of this work the author used Claude (Anthropic) to generate and debug analysis code, to assist with experimental design and statistical procedures, to search for and summarise related literature, and to structure and draft the manuscript text. After using this tool, the author reviewed and verified the code, the experimental logic, the reported results and the references, edited the content as needed, and takes full responsibility for the content of the publication.

\bibliographystyle{plainnat}
\bibliography{references}
\end{document}